\documentclass[10pt,conference]{IEEEtran}
\usepackage{xcolor,soul,framed} 
\usepackage[noadjust]{cite}

\colorlet{shadecolor}{yellow}

\usepackage[pdftex]{graphicx}
\graphicspath{{../pdf/}{../jpeg/}}
\DeclareGraphicsExtensions{.pdf,.jpeg,.png}
\usepackage[caption=false, font=footnotesize]{subfig}
\usepackage{amssymb,mathtools}
\usepackage{array}
\usepackage{mdwmath}
\usepackage{mdwtab}
\usepackage{eqparbox}
\usepackage{url}
\usepackage[ruled,vlined,linesnumbered]{algorithm2e}
\usepackage{enumitem}
\usepackage[mathcal]{euscript}

\usepackage{tabularx}
\usepackage{multirow}
\usepackage{booktabs}
\usepackage{makecell}
\usepackage{aligned-overset}
\usepackage{url}
\usepackage{multicol} 
\usepackage{balance}
\usepackage{bbm}
\usepackage{amsmath}
\usepackage{amsthm}
\usepackage{stfloats}
\usepackage{pifont}

\graphicspath{{./Figures/}}

\newtheorem{Theorem}{Theorem}

\renewcommand{\vec}[1]{\boldsymbol{\mathrm{#1}}}

\newcommand{\RIS}{\mathtt{RIS}}

\newcommand{\user}{\mathtt{UE}}

\newcommand{\SINR}{\mathrm{SINR}}

\newcommand{\pl}{\mathrm{PL}}

\IEEEoverridecommandlockouts
\usepackage{eso-pic}

\usepackage[hidelinks]{hyperref}
\usepackage{xcolor}

\begin{document}

\title{LEO-Assisted UAV-RIS Networks for Resilient Post-Disaster FR3 Communications}

\author{
\IEEEauthorblockN{Muddasir Rahim~(\textit{Member,~IEEE})}
\IEEEauthorblockA{
\textit{Dept. of Computer and Software}\\
\textit{ Engineering, Polytechnique Montréal}\\
Montréal, Canada\\
muddasir.rahim@polymtl.ca}
\and
\IEEEauthorblockN{Irfan Azam~(\textit{Member,~IEEE})}
\IEEEauthorblockA{
\textit{Dept. of Computer and Software}\\
\textit{ Engineering, Polytechnique Montréal}\\
Montréal, Canada\\
irfan.azam@polymtl.ca}
\and
\IEEEauthorblockN{Soumaya Cherkaoui~(\textit{Senior Member,~IEEE})}
\IEEEauthorblockA{
\textit{Dept. of Computer and Software}\\
\textit{ Engineering, Polytechnique Montréal}\\
Montréal, Canada\\
soumaya.cherkaoui@polymtl.ca}
}
\maketitle

\begin{abstract}
Natural disasters can severely damage terrestrial communication infrastructure, resulting in prolonged service outages. This paper investigates the upper mid-band (FR3) communication architecture in which a low Earth orbit (LEO) satellite serves ground user equipment (UEs) through unmanned aerial vehicle (UAV)-mounted reconfigurable intelligent surfaces (RISs). In the proposed architecture, the terrestrial base station is assumed to be unavailable due to the disaster, while the LEO satellite provides wireless connectivity via multiple UAV-mounted RISs deployed over the affected area. To efficiently utilize the available resources, we formulate a matching-based UE-RIS allocation problem with the objective to improve the achievable network data rate of all UEs while satisfying the capacity limits of the RISs. The formulated assignment optimization is addressed using a many-to-one deferred acceptance algorithm, in which association decisions account for link quality and the limited number of UEs supported by each RIS. Numerical evaluations under different deployment and system configurations show that our approach achieves higher network sum rates than greedy and random association strategies, demonstrating the potential of aerial RIS deployments for restoring FR3 connectivity in disaster-affected areas.
\end{abstract}

\section{INTRODUCTION}\label{introduction}
The advancement of sixth-generation (6G) wireless networks is motivated by the growing demand for high data rates, ubiquitous coverage, massive connectivity, and dependable communication services to support next-generation applications. These requirements become particularly critical in post-disaster scenarios, where terrestrial communication infrastructure may be partially or completely damaged, resulting in severe service disruptions for rescue teams and affected users equipment (UEs)~\cite{6GIoT,rahim2024jpusa,rahim2024joint}.  To restore network connectivity under such challenging conditions, future wireless networks must provide rapid deployment, flexible coverage, and reliable communication without relying solely on conventional terrestrial infrastructure. In this regard, the upper mid-band (UMB), commonly known as frequency range 3 (FR3), is gaining increasing attention as a potential spectrum resource for 6G communications~\cite{rahim2026dual}. Spanning frequencies from 7 to 15 GHz, FR3 provides a favorable balance between the bandwidth constraints of sub-6 GHz networks and the substantial propagation attenuation associated with millimeter-wave and terahertz communications~\cite{chaves2024coverage,bjornson2025enabling,rahim2025maximizing,rahim2026dynamic}. Consequently, FR3 is well suited for providing both enhanced capacity and wide-area coverage in emergency communication scenarios.

Nevertheless, exploiting FR3 frequencies in infrastructure-limited environments introduces propagation challenges. Signal attenuation, obstruction by surrounding objects, and reduced penetration through physical barriers can restrict coverage, particularly when conventional network infrastructure is unavailable~\cite{cui20236g,khan2022urllc,rahim2026ris}. Reconfigurable intelligent surfaces (RISs) offer a potential means of improving wireless propagation by controlling the phase response of their reflecting elements. Their passive operation also makes them attractive for communication architectures where energy consumption and infrastructure requirements are important considerations~\cite{huang2019reconfigurable}.Previous research has examined RIS-based channel enhancement, resource management, and association mechanisms across different wireless network configurations~\cite{rahim2024multi,kara2024reconfigurable,rahim2026reliable}. Meanwhile, recent studies primarily consider the terrestrial communication networks and assume the availability of ground infrastructure, which is often unrealistic in post-disaster scenarios.

Non-terrestrial networks (NTNs) have emerged as a promising solution for extending wireless coverage beyond the reach of conventional terrestrial infrastructure, particularly in remote and disaster-affected regions. Among NTN platforms, low Earth orbit (LEO) satellites offer wide-area connectivity, lower propagation latency than geostationary satellites, and the ability to provide communication services independently of damaged terrestrial networks~\cite{rahim2026hierarchical,azari2022evolution,rahim2026joint}. Nevertheless, direct LEO-to-user links may still experience severe blockage or unfavorable propagation conditions, particularly in dense urban environments. Integrating unmanned aerial vehicle (UAV)-mounted RISs with LEO satellite communications offers an effective solution by creating favorable reflected propagation paths while preserving the low-power operation of passive RIS technology~\cite{you2022enabling,mohsan2023irs,rahim2026irs}. Compared with fixed terrestrial RIS deployments, UAV-mounted RISs provide greater deployment flexibility, enabling adaptive positioning to improve coverage and communication reliability during emergency response operations.

Recent studies have explored the integration of RIS technology into satellite and UAV communication systems~\cite{tian2023hybrid,rahim2025hierarchical,RIS_STIN}. However, efficient UE association in LEO-assisted UAV-mounted RIS networks remains insufficiently investigated. In particular, determining the optimal association between UEs and UAV-mounted RISs under practical RIS capacity constraints is a challenging mixed-integer optimization problem. To tackle the above-mentioned challenges, this paper proposes a matching-based UE association framework for LEO-assisted UAV-mounted RIS networks operating in the FR3 spectrum for post-disaster communications. Specifically, a many-to-one deferred acceptance matching algorithm is developed to associate UEs with UAV-mounted RISs while maximizing the network sum rate under RIS capacity constraints. Numerical results show that our scheme achieves higher network sum rates than conventional greedy and random association methods, demonstrating its potential to enhance FR3 connectivity in post-disaster scenarios.

\subsection{Contributions}\label{contributions}
Reliable communication in post-disaster scenarios remains challenging due to the failure of terrestrial communication infrastructure. Although LEO satellites can provide wide-area connectivity, efficiently associating UEs with multiple UAV-mounted RISs is essential to improve communication performance and effectively utilize resources. To address these challenges, this work proposes a matching-based UE association approach for FR3 networks integrating LEO satellites and UAV-mounted RISs. The main contributions are outlined as bellow:
\begin{itemize}
  \item We investigate a novel LEO-assisted UAV-mounted RIS network architecture for post-disaster communications in the FR3 spectrum. In the proposed architecture, the terrestrial communication infrastructure is assumed to be unavailable, while the LEO satellite and multiple UAV-mounted RISs cooperatively restore wireless connectivity for ground UEs.
  \item We establish a capacity-constrained UE-RIS association formulation aimed at improving the aggregate network rate. A many-to-one deferred acceptance algorithm is employed to construct feasible assignments using channel-dependent preferences.
  \item We assess the proposed association method through numerical simulations and compare its performance with greedy and random assignment strategies under varying UAV altitudes, RIS deployment densities, reflecting-element configurations, and satellite transmit power budgets.
\end{itemize}
\section{System Model and Problem Formulation} \label{model}
\begin{figure}[!t]
     \centering
\includegraphics[width=\linewidth]{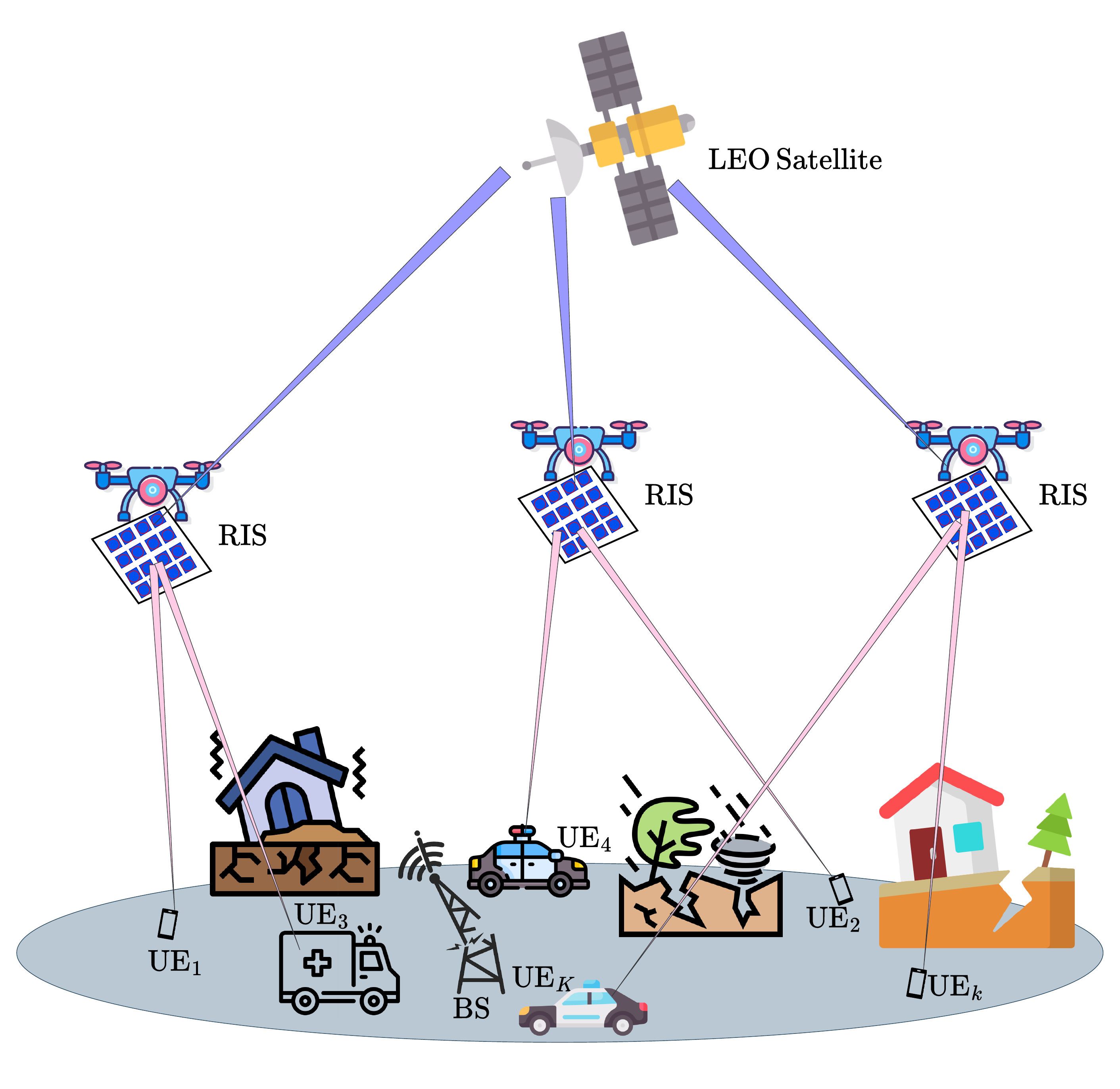}
    \caption{Network model of the considered RIS-aided NTN architecture for disaster-stricken areas where UAVs restore connectivity in the FR3 band.}
     \label{m1}   
\end{figure}

We consider a post-disaster communication network consisting of a LEO satellite, a set of $L$ UAV-mounted RISs, and $K$ UEs, as illustrated in Fig.~\ref{m1}. Following a disaster, the terrestrial communication infrastructure is assumed to be unavailable due to severe damage. Consequently, the LEO satellite serves as the primary communication source, while the UAV-mounted RISs are strategically deployed over the affected area to reflect the satellite signals and restore wireless connectivity for ground UEs. The set of UAV-mounted RISs is denoted by $\mathcal{L}=\{\RIS_{1},\RIS_{2},\ldots,\RIS_{l},\ldots,\RIS_{L}\}$. Each UAV-mounted RIS is equipped with $M=M_x\times M_y$ passive reflecting elements, where $M_x$ and $M_y$ denote the numbers of reflecting elements along the horizontal and vertical directions, respectively. In the Cartesian coordinate system, the locations of the $k^{th}$ UE ($\user_k$), the $l^{th}$ UAV-mounted RIS ($\RIS_l$), and the LEO satellite are represented by $\mathbf{p}_{k}=(x_k,y_k,z_k)$, $\mathbf{p}_{l}=(x_l,y_l,z_l)$, and $\mathbf{p}_{s}=(x_s,y_s,z_s)$, respectively.

\subsection{Channel Model of the Considered Network}
The LEO satellite provides wide area wireless coverage, while the UAV-mounted RISs intelligently reflect the satellite signals to improve channel quality, mitigate blockage effects, and extend network coverage. To efficiently utilize the available aerial resources, each UE is associated with a single UAV-mounted RIS according to the proposed matching-based UE-RIS association framework, subject to the capacity constraints of the UAV-mounted RISs.

 The channel between the LEO satellite and $\RIS$ is represented by $\vec{H_{s,a}}\in\mathbb{C}^{M\times N}$, which can be written as
 
\begin{align}\label{channel-L-U}
[\vec{H}_{s,l}]_{n,m}
&=
g_{(s,n),(l,m)}
\nonumber\\&=
\sqrt{\pl_{(s,n),(l,m)}}
\,e^{-j\omega d_{s,l}},
\end{align}
where $\pl_{(s,n),(l,m)}$ denotes the propagation loss from the $n^{th}$ satellite antenna and the $m^{th}$ reflecting element of $\RIS_l$, while $d_{s,l}$ specifies the distance between the LEO satellite and $\RIS_l$.

Furthermore, the $\RIS_l$ to $\user_k$  channel is characterized by the vector $\vec{h}_{l,k}\in\mathbb{C}^{M}$, which is expressed as

\begin{align}\label{channel_uirs_user}
[\vec{h}_{l,k}]_m
&=
h_{(l,m),k}
\nonumber\\&=
\sqrt{\pl_{(l,m),k}}
\,e^{-j\omega d_{l,k}},
\end{align}
where $\pl_{(l,m),k}$ represents the propagation loss from the $m^{th}$ element of $\RIS_l$ to $\user_k$, while $d_{l,k}$ is the distance between $\RIS_l$ and $\user_k$. The association between $\user_k$ and $\RIS_l$ is represented by the binary variable $\psi_{k,l}\in\{0,1\}$, where if $\user_k$ is paired with the $\RIS_l$ then $\psi_{k,l}$ is set to $1$, and $0$ otherwise. 

The effective downlink channel corresponding to $\user_k$ is then formulated as

\begin{align}\label{eq:effective_channel}
\vec{g}_k=\sum_{l=1}^{L}
\psi_{k,l} \vec{H}_{s,l}^{\sf H}\vec{\Theta_l}\vec{h}_{l,k},
\end{align}
where $\Theta_l$ represents the RIS reflection matrix, configured with ideal phase shifts to enhance the reflected signal power, assuming unit reflection amplitude for each RIS element. Using the channel defined as~\eqref{eq:effective_channel}, the signal-to-interference-and-noise ratio (SINR) at $\user_k$ is obtained as

\begin{equation}\label{sinr}
\text{SINR}_{k} = \frac{p_{k}|(\mathbf{g}_{k})^{\sf H} {\vec{w}}_k|^2}{\sum_{i \neq k}^{K}p_i|(\mathbf{g}_{k})^{\sf H} {\vec{w}}_i|^2 + \sigma^2},
\end{equation}
where $p_k$ represents scaling factor of power  and ${\vec{w}}_k$ represents the beamforming vector associated with $\user_k$. The noise term $n_k$ is modeled as additive white Gaussian noise (AWGN) with zero mean while variance of $\sigma^2$. Accordingly, data rate of $\user_k$ is expressed as

\begin{align}\label{rate}
   R_{k} &=\log_2(1+\SINR)\nonumber\\&=\log_2\Bigg(1 + \frac{p_{k}|(\mathbf{g}_{k})^{\sf H} {\vec{w}}_k|^2}{\sum_{i \neq k}^{K}p_i|(\mathbf{g}_{k})^{\sf H} {\vec{w}}_i|^2 + \sigma^2}\Bigg).
\end{align}
\subsection{Optimization Problem Formulation}\label{OP}
In the proposed post-disaster network, the LEO satellite provides connectivity to ground UEs via UAV-mounted RISs. Each UE's achievable rate is influenced by its serving RIS and the associated channel conditions. Therefore, our objective is to optimize UE-RIS associations to improve network sum rate subject to the serving capacity limitations of the UAV-mounted RISs. Since each UE can be paired with atmost one RIS, whereas each RIS can simultaneously serve multiple UEs up to the RIS capacity, the resulting maximization problem is expressed as
\begin{figure}[!tb]
     \centering
\includegraphics[width=\linewidth]{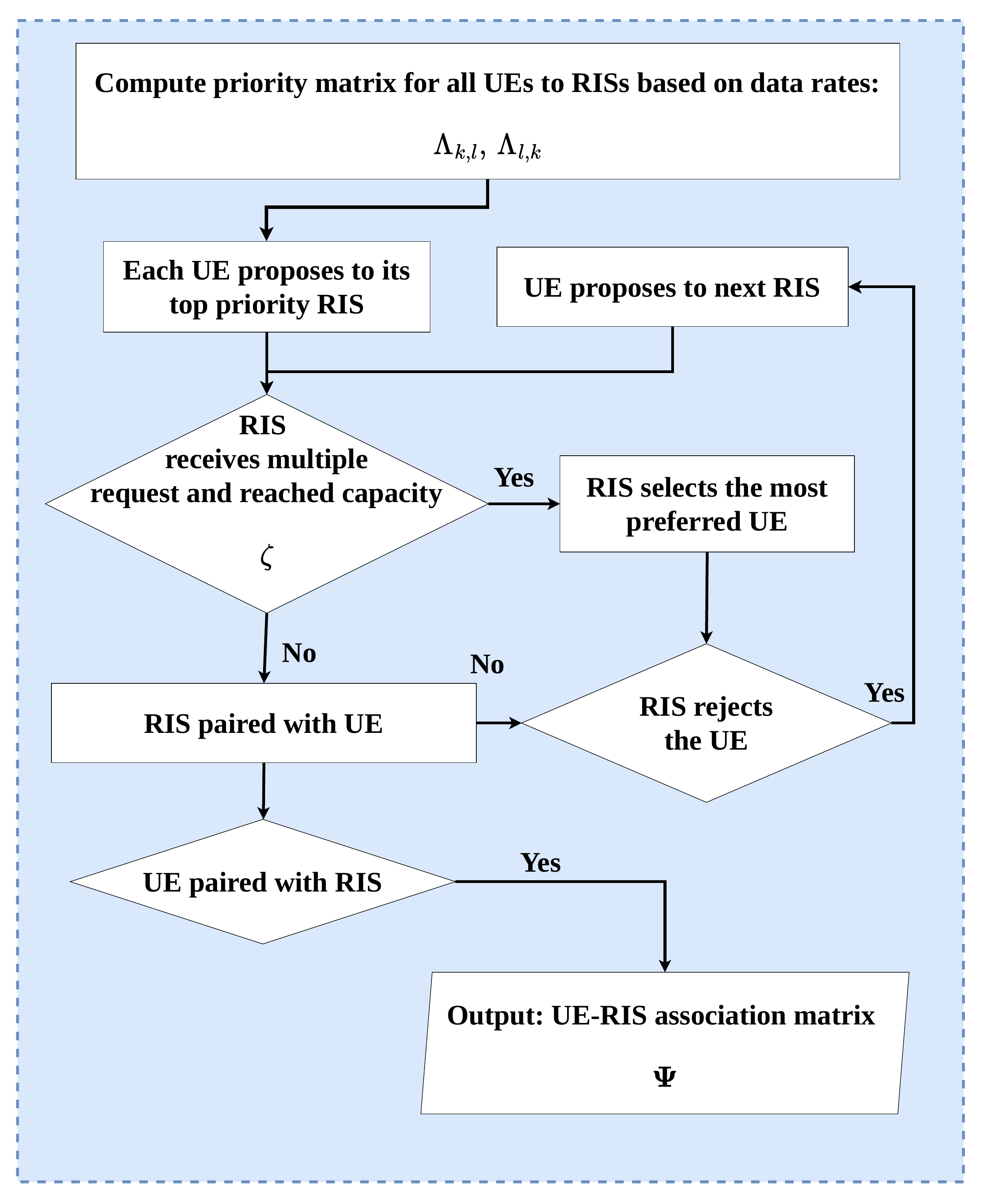}
     \caption{Flowchart of the considered many-to-one deferred acceptance algorithm for UE-RIS association in FR3 LEO-assisted UAV-mounted RIS networks.}
     \label{flow}   
\end{figure}

\begin{subequations}\label{eq_opt_prob}
\begin{alignat}{2}
&\mathcal{P}: \underset{\vec{ \Psi}}{\text{ maximize}}
&
&\quad\sum_{k=1}^K R_k, \label{eq_optProb}\\ 
&\text{subject to} 
 &&\mathcal{C}1:\quad  \psi_{k,l}\in\{0,1\}, \ \forall k\in K, \label{eq_constraint4}\\
 &&&\mathcal{C}2:\quad \sum_{l=1}^{L} \psi_{k,l} \le 1,\ \forall k\in K, \label{eq_constraint5}\\ 
 &&&\mathcal{C}3:\quad \sum_{k=1}^{K} \psi_{k,t} \le \zeta,\ \forall l\in L, \label{eq_constraint6}
\end{alignat}
\end{subequations}
where $\zeta$ represents the maximum number of UEs that each RIS can accommodate. The constraints are described as follows:
\begin{itemize}
    \item $\mathcal{C}1$: Imposes binary assignment decisions.
    \item $\mathcal{C}3$: Ensures that UEs can be paired with one RIS.
    \item $\mathcal{C}3$: Implements maximum capacity of individual RIS.
\end{itemize}
\section{Proposed Many-to-One Deferred Acceptance Framework}\label{proposed}

Problem~\eqref{eq_opt_prob} involves discrete UE-RIS assignment variables, leading to a combinatorial optimization problem. Furthermore, the achievable rate defined in~\eqref{rate} varies with the selected UAV-mounted RIS and its associated channel characteristics. Since each RIS can accommodate only a limited number of UEs, assigning one UE to a particular RIS may restrict the association opportunities available to others. To efficiently handle these competing association requirements, we adopt a many-to-one deferred acceptance matching approach.

The proposed association procedure is depicted in Fig.~\ref{flow} . At the beginning, each UE determines its preference ordering over the available UAV-mounted RISs based on the corresponding achievable rates. Likewise, each RIS prioritizes candidate UEs according to their supported rates. The algorithm then performs successive proposal and selection rounds. During each round, an unmatched UE requests association with its highest-ranked RIS that has not previously rejected it. A RIS with sufficient capacity tentatively accommodates the requesting UEs. When the number of candidates exceeds its serving limit $\zeta$, the RIS retains only the highest-ranked UEs and declines the remaining requests. Rejected UEs subsequently approach their next preferred RISs, and the procedure repeats until no additional proposals are possible. The final associations are represented by the matrix $\mathbf{\Psi}$, which satisfies the serving capacity restrictions of the UAV-mounted RISs. Under fixed preference rankings, the deferred acceptance procedure produces a stable many-to-one matching, thereby providing a computationally efficient mechanism for coordinating UE associations in the considered network.

\begin{Theorem}\label{T3}
The proposed algorithm in Fig.~\ref{flow} terminates after a finite number of iterations and converges to a stable many-to-one matching between the $K$ UEs and the $L$ RISs. Furthermore, the computational complexity is $O(L\times K)$.
\end{Theorem}
\begin{IEEEproof}
All unpaired UEs propose to the RISs according to the preference list and never proposes to the same RIS more than once. Consequently, maximum number of possible proposals is bounded by $L\times K$. During each proposal, a receiving RIS either accepts the proposal if it has available capacity or compares the new proposer with the currently associated UEs, retaining the preferred UEs and rejecting the others. Since every proposal permanently removes one candidate RIS from the UE's remaining preference list, the total number of proposals decreases monotonically, and the process must end after at most $L\times K$ proposal events. Upon termination, no unmatched UE-RIS pair can mutually improve their assignment because each UE has either been matched to the most preferred feasible RIS or has exhausted the preference list, while each RIS retains the most preferred UEs subject to the RIS capacity constraint. Therefore, the resulting matching is stable. Since the maximum number of proposal events is bounded by $K\times L$, the complexity of our scheme is $O(L\times K)$.
\end{IEEEproof}

\section{Simulation Results}\label{sim}
\subsection{Simulation Setup}
We use Monte Carlo simulations to examine the achievable sum rate of the considered LEO-UAV-RIS network. The considered FR3 post-disaster communication network consists of a LEO satellite equipped with $N=64$ antennas, $L$ UAV-mounted RISs, and $K=20$ ground UEs randomly distributed over a $1000\times1000~\mathrm{m}^2$ disaster area. Each UAV-mounted RIS comprises $100\times100$ passive reflecting elements, where the side length of each reflecting element is $\lambda/2$, with $\lambda$ denoting the carrier wavelength. The carrier frequency and channel bandwidth are set to $15$ GHz and $400$ MHz, respectively. The satellite transmit power budget is $45$ dBm, distributed equally among the served UEs. Receiver noise is modeled using a power spectral density of $-174$ dBm/Hz and a noise figure of $10$ dB. Rician fading with a factor of $10$ is considered for the satellite-assisted links. The UAV altitude is varied between $100$ and $1000$ m to examine its effect on the achievable network rate. The numerical experiments are implemented in MATLAB, with the remaining simulation settings provided in Table~\ref{tab:sim}.
\begin{table}[!tb]
\centering
\renewcommand{\arraystretch}{1.5}
\setlength{\tabcolsep}{10pt}
\caption{Simulation parameters}
\label{tab:sim}
\begin{tabular}{l @{\hspace{10mm}} l}
\hline
\textbf{Parameters} & \textbf{Values} \\ \hline

Network area ${[}\text{m}^2{]}$& $1000$ \\
Transmit power budget {[}dBm{]} & $45$ \\
Carrier frequency {[}GHz{]} & $15$ \\
Channel bandwidth {[}MHz{]} & $400$  \\
Number of reflectors & $100\times100$ \\
LEO satellite antennas & $64$ \\
Side length of reflectors {[}m{]} & ${\lambda}/{2}$ \\
UAV altitude {[}m{]} & $300$\\
Power density of noise {[}dBm/Hz{]} & -$174$ \\
Noise figure {[}dB{]} & $10$ \\

\hline
\end{tabular}
\end{table}

 \subsection{Benchmark Schemes}
To evaluate the performance of the proposed matching-based UE-RIS association framework, two conventional association strategies are considered as benchmarks:
\begin{itemize}
 \item \textbf{Greedy Association (GA):} UEs are assigned sequentially to UAV-mounted RISs according to their achievable data rates. Each UE selects the RIS offering the highest rate among those with available serving capacity. If its most preferred RIS is fully occupied, the UE is allocated to the next highest-ranked RIS with an available association slot.
 \item \textbf{Random Association (RA):} Each UE is assigned to a randomly selected UAV-mounted RIS with available serving capacity, irrespective of the corresponding channel quality or achievable data rate.
\end{itemize}

\subsection{Performance Evaluation}
\begin{figure}[!t]
     \centering
\includegraphics[width=\linewidth]{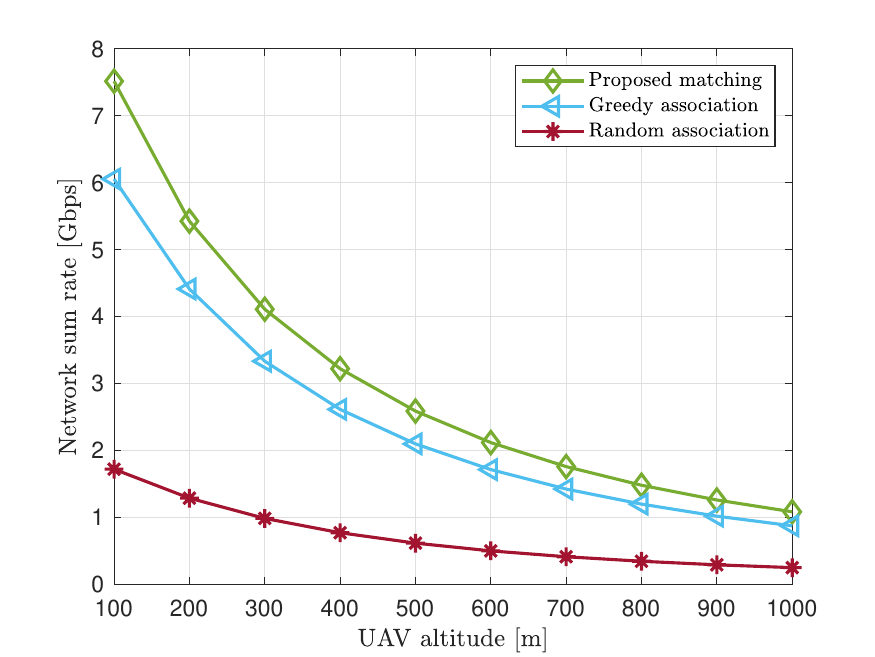}
     \caption{Network sum rate versus the altitude of the UAV-mounted RIS.}
     \label{rate_height}   
\end{figure}

Fig.~\ref{rate_height} illustrates the achievable network sum rate versus the UAV altitude. As the UAV altitude increases, the network sum rate decreases for all association schemes due to the longer LEO-to-UAV and UAV-to-UE propagation distances, which result in higher path loss and weaker channel gains. Consequently, the achievable data rates of the UAV-assisted links are reduced, leading to a lower overall network sum rate. Nevertheless, the proposed scheme consistently achieves the highest network sum rate by efficiently associating UEs with the most suitable UAV-mounted RISs while satisfying their capacity constraints. In contrast, the GA scheme exhibits lower performance because of the sequential assignment strategy, whereas the RA scheme achieves the lowest network sum as shown in Fig.~\ref{rate_height}.
\begin{figure}[!t]
     \centering
\includegraphics[width=\linewidth]{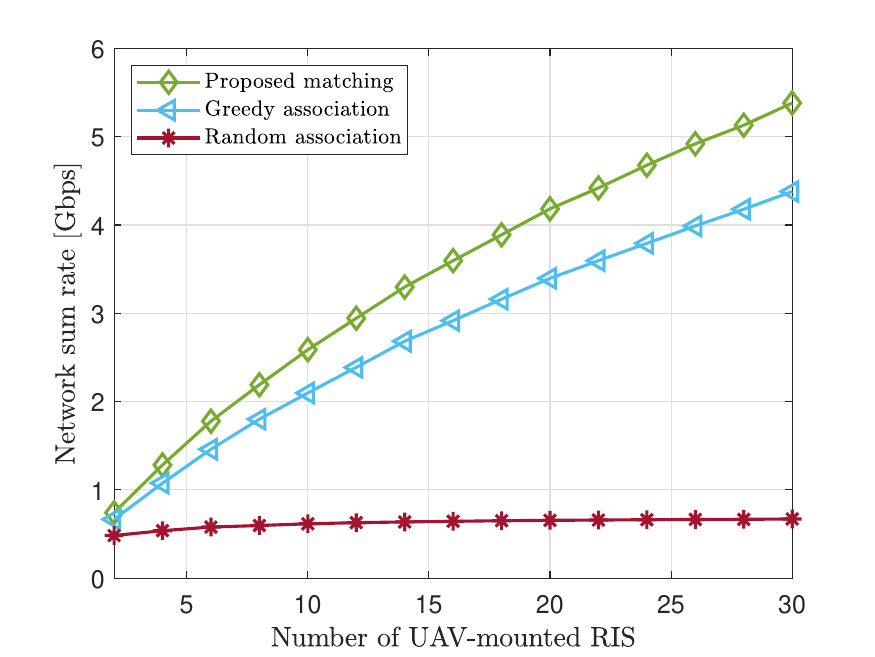}
     \caption{Network sum rate versus the number of UAV-mounted RIS~($L$).}
     \label{rate_uav}   
\end{figure}

Fig.~\ref{rate_uav} shows the achievable network sum rate versus the number of UAV-mounted RISs. As the number of deployed UAV-mounted RISs increases, the achievable network sum rate gradually improves because additional UAV-mounted RISs provide greater spatial diversity, enhance signal quality, and increase the available association opportunities for ground UEs. Consequently, UEs can be associated with more favorable UAV-mounted RISs, leading to more efficient utilization of aerial communication resources and improved network sum rate. Furthermore, the proposed matching-based UE-RIS association framework consistently achieves the highest network sum rate by jointly considering UE preferences and UAV-mounted RIS capacity constraints. In contrast, the GA scheme provides lower performance due to sequential assignment strategy without reassignment, while the RA scheme exhibits the lowest performance because it ignores channel conditions and UE preferences during the association process.

\begin{figure}[!t]
     \centering
\includegraphics[width=\linewidth]{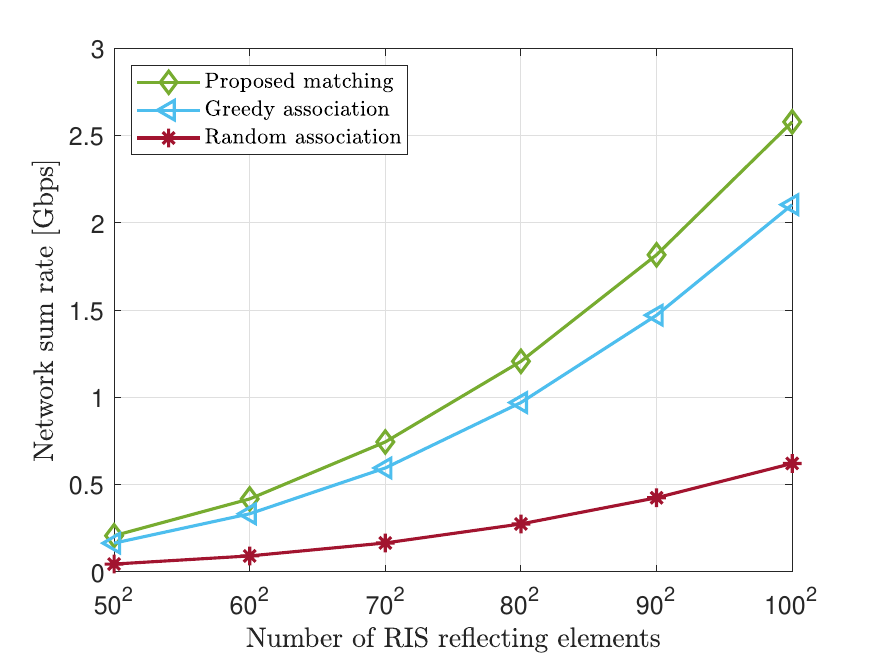}
     \caption{Network sum rate versus the number of reflecting elements ($M$) per UAV-mounted RIS.}
     \label{rate_reflectors}   
\end{figure}

Fig.~\ref{rate_reflectors} presents the network rate obtained with different RIS array sizes. Increasing the number of reflecting elements strengthens the effective cascaded channel gain under the adopted reflection model. This improvement translates into higher achievable rates for all association strategies, with the proposed method retaining its advantage through channel aware assignment decisions.

\begin{figure}[!t]
     \centering
\includegraphics[width=\linewidth]{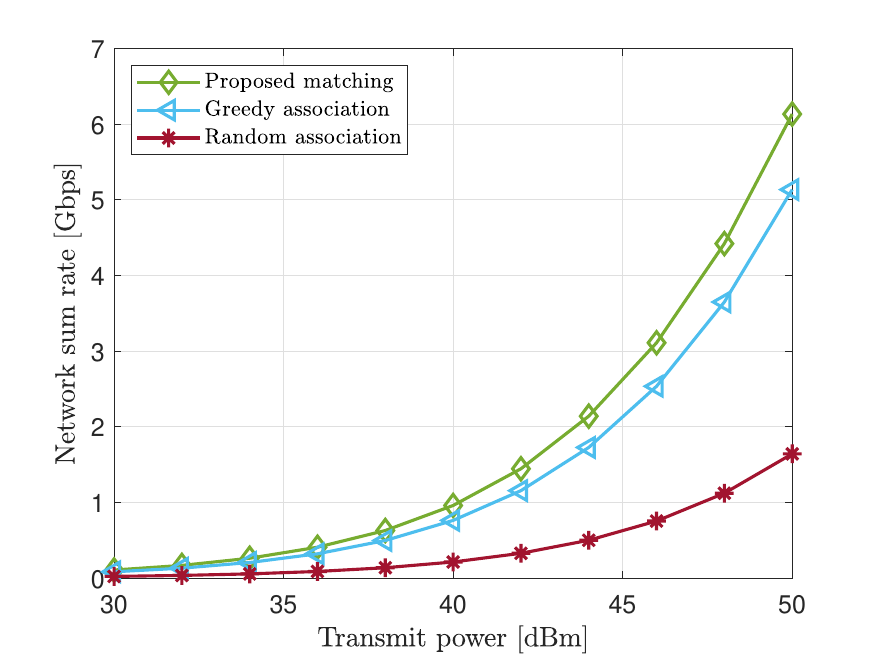}
     \caption{Network sum rate versus the transmit power budget.}
     \label{rate_power}   
\end{figure}
Fig.~\ref{rate_power} 
evaluates the association schemes over different satellite power budgets. Increasing the available transmission power improves the received signal quality and the resulting network sum rate. The proposed matching algorithm provides highest rate among the evaluated schemes, followed by greedy association and random association.

\section{Conclusions}\label{conc}
This work examined the UE-RIS allocation problem in FR3 post-disaster communication networks integrating LEO satellites with UAV-mounted RISs. To enhance the overall network performance, a many-to-one matching-based pairing scheme is developed with the objective of improving the sum rate while ensuring compliance with the serving capacity limitations of individual UAV-mounted RISs. The proposed framework efficiently associates UEs with the most appropriate UAV-mounted RIS according to channel conditions and resource availability, thereby improving network performance and restoring connectivity in disaster-affected areas. Numerical results confirmed that the proposed approach achieved higher network sum rates than conventional greedy and random association methods across the evaluated scenarios. This improvement is attributed to the effective selection of UAV-mounted RISs based on channel conditions and available serving capacity. Furthermore, the results highlight the potential of the scheme to enhance spectral efficiency and restore wireless connectivity in FR3 post-disaster networks. Future work can focus on the joint power allocation with UE association, UAV trajectory, and RIS beamforming, as well as the development of robust algorithms for imperfect channel state information, UE mobility, and dynamic post-disaster environments.
\bibliographystyle{IEEEtran}
\balance
\bibliography{References}

\end{document}